\documentclass[
 amsmath,amssymb,
 prl, reprint,
 superscriptaddress
]{revtex4-2}
\usepackage{graphicx}
\usepackage{bm}
\usepackage{booktabs}
\usepackage{xcolor}
\usepackage[utf8]{inputenc}
\usepackage[T1]{fontenc}
\usepackage{mathptmx}
\usepackage[colorlinks=true,linkcolor=blue,citecolor=blue,urlcolor=blue]{hyperref}

\begin{document}
\title{End-to-end inverse design of 3D printed micro ion traps for quantum computing}

\author{Nathaniel Morrison}
\affiliation{Department of Physics, University of California, Berkeley, CA 94720, USA}

\author{Kento Taniguchi}
\affiliation{Department of Physics, University of California, Berkeley, CA 94720, USA}
\affiliation{Challenge Institute for Quantum Computation, University of California, Berkeley, CA 94720, USA}

\author{Abhinav Parakh}
\affiliation{Materials Engineering Division, Lawrence Livermore National Laboratory, Livermore, CA, USA}

\author{Xujia He}
\affiliation{Department of Physics, University of California, Berkeley, CA 94720, USA}

\author{Nathaniel Q. Burdick}
\affiliation{Quantinuum, Brooklyn Park, MN, USA}

\author{Xiaoxing Xia}
\affiliation{Materials Engineering Division, Lawrence Livermore National Laboratory, Livermore, CA, USA}

\author{Hartmut H\"affner}
\affiliation{Department of Physics, University of California, Berkeley, CA 94720, USA}
\affiliation{Challenge Institute for Quantum Computation, University of California, Berkeley, CA 94720, USA}

\author{Eric Y. Ma}
\affiliation{Department of Physics, University of California, Berkeley, CA 94720, USA}
\affiliation{Lawrence Berkeley National Laboratory, Berkeley, CA 94720, USA}
\affiliation{Department of Electrical Engineering and Computer Sciences, University of California, Berkeley, CA 94720, USA}
\email{eric.y.ma@berkeley.edu}

\date{\today}

\begin{abstract}
\noindent Ion traps are a leading platform for scalable quantum computers. State-of-the-art implementations use surface traps that are highly scalable but suffer from reduced depth, lower frequencies, and greater noise compared to macroscopic 3D traps. Recently, 3D printed micro ion traps have emerged as a compelling alternative that retains the benefits of both approaches and opens up a large 3D design space difficult to explore with conventional design methods. Here we demonstrate end-to-end freeform inverse design of 3D printed micro ion traps. We directly minimize two-qubit gate infidelity by co-designing electrode geometries and gate protocols, combining GPU-accelerated simulation with a differentiable ten-channel error model. We realize infidelity reductions of 5.1--8.2 relative to heuristic designs and fabricate the optimized structures. These results demonstrate the potential of freeform inverse design acting directly on high-level performance metrics for future quantum hardware.
\end{abstract}

\maketitle

Trapped ions are a leading platform for fault-tolerant quantum computing, combining long coherence times with high-fidelity single- and two-qubit operations~\cite{bruzewiczTrappedionQuantumComputing2019,ballanceHighFidelityQuantumLogic2016,gaeblerHighFidelityUniversalGate2016,clarkHighFidelityBellStatePreparation2021,loschnauerScalableHighfidelityAllelectronic2024}. Scaling trapped ion processors requires both high-fidelity traps with entangling-gate errors well below the error-correction threshold and architectures which can be fabricated en masse~\cite{kielpinskiArchitectureLargescaleIontrap2002,pinoDemonstrationTrappedionQuantum2021,fowlerSurfaceCodesPractical2012}. 

In recent years, on-chip surface traps, composed of lithographically defined 2D electrodes, have been the platform of choice for some of the most powerful quantum computers~\cite{Ransford2025Helios,pinoDemonstrationTrappedionQuantum2021,seidelinMicrofabricatedSurfaceelectrodeIon2006}. While large arrays of these micrometer-sized traps can be quickly and inexpensively printed, they suffer from generally higher noise, lower trap depth, and lower operational frequencies compared to 3D benchtop-scale traps~\cite{Nguyen2025TrapDesign}. Recent advances in microscale 3D printing~\cite{gu3DNanolithographyMetalens2025}, however, offer a third alternative: three-dimensional on-chip ion traps, offering better confinement and less heating compared to surface traps while remaining similarly scalable~\cite{xu3DprintedMicroIon2025}. This new platform also offers much greater design freedom, and with it much greater opportunity to improve performance, as electrodes may take arbitrary, freeform topologies in three dimensions with $\sim$100 nm-scale precision~\cite{gu3DNanolithographyMetalens2025}. 

The vast freeform 3D design space is difficult to explore effectively through human intuition alone. Both planar and 3D traps are typically human-designed with a handful of machine-optimized geometric parameters~\cite{schulzOptimizationSegmentedLinear2006,madsenCompactToroidalIontrap2010,decaroliDesignFabricationCharacterization2021,taniguchiFeasibilityStudy3DPrinted2025}, severely constraining the design space. Control protocols are typically optimized independently of electrode geometry, rather than being co-designed with the hardware to maximize synergy~\cite{schulzOptimizationSegmentedLinear2006,burtonTransportMultispeciesIon2023}. 

Furthermore, these parameters are typically tuned to optimize proxies such as trap depth, potential curvature, harmonicity or transport barriers~\cite{houseAnalyticModelElectrostatic2008,schmiedOptimalSurfaceelectrodeTrap2009,madsenCompactToroidalIontrap2010,aminiScalableIonTraps2010,wrightReliableTransportMicrofabricated2013,mokhberiOptimisedSurfaceelectrodeIontrap2017,zhangOptimizationImplementationSurfaceelectrode2022,taniguchiFeasibilityStudy3DPrinted2025,brownnuttIontrapMeasurementsElectricfield2015,sedlacekDistanceScalingElectricfield2018}, rather than directly optimizing for overall gate infidelity. Gate infidelity arises from many coupled mechanisms, including anomalous heating from nearby surfaces~\cite{turchetteHeatingTrappedIons2000,brownnuttIontrapMeasurementsElectricfield2015}, voltage noise and stray fields displacing the ions relative to the optical phase of the gate lasers or shifting motional frequencies~\cite{ballanceHighFidelityQuantumLogic2016,pinoDemonstrationTrappedionQuantum2021}, thermal motion and anharmonic coupling~\cite{roosNonlinearCouplingContinuous2008,nieCoherenceLimitTrappedIon2009}, photon-scattering errors~\cite{ozeriErrorsTrappedionQuantum2007,mooreLaserinducedErrorsTrapped2023} and more. These mechanisms depend on both electrode geometry and gate operation, and different mechanisms often pull the design in opposite directions. Optimizing for proxies therefore leaves the algorithm unable to resolve trade-offs among infidelity mechanisms and yields suboptimal designs. Co-designing both the freeform 3D geometry and the gate protocol to directly minimize the two-qubit gate infidelity promises the greatest improvements in gate performance.

\begin{figure*}[!t]
\centering
\includegraphics[width=1.0\textwidth]{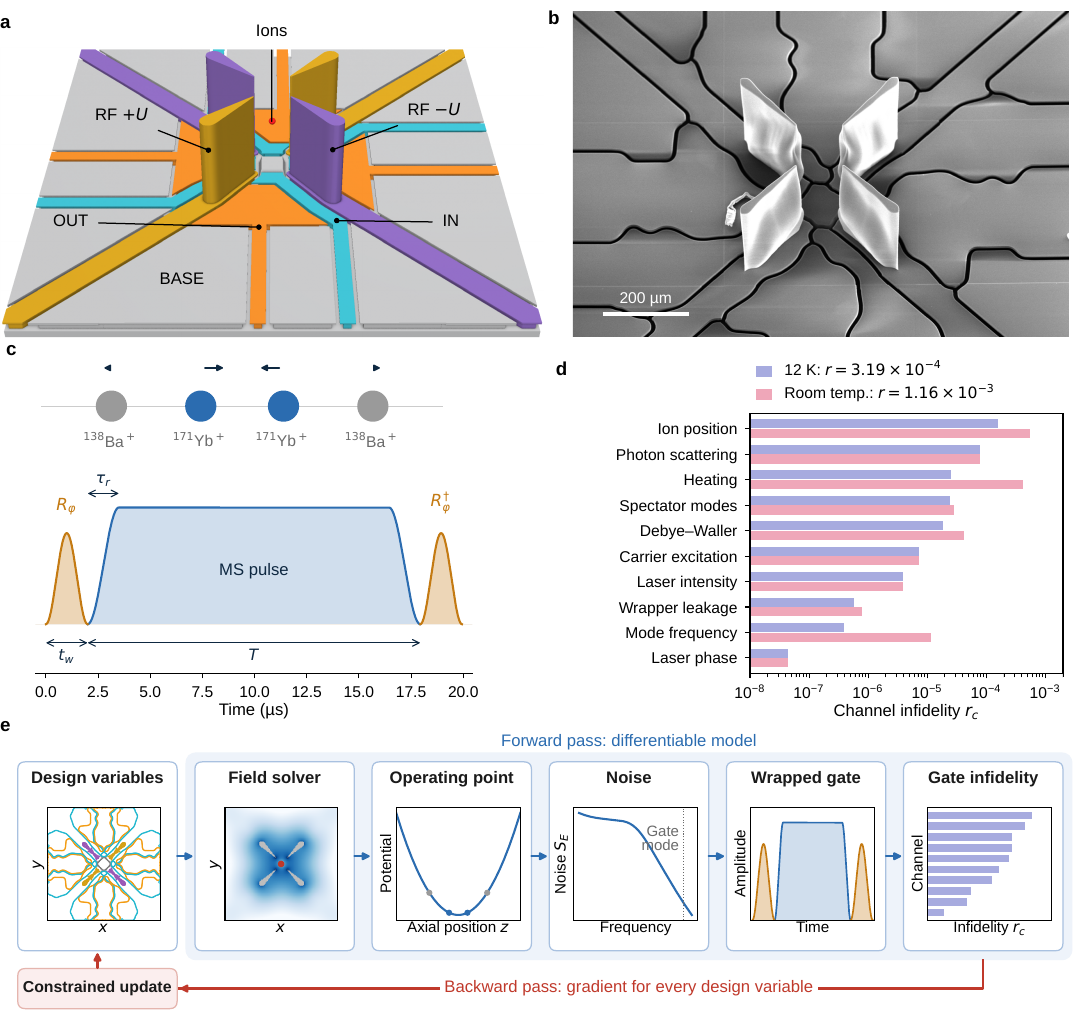}
\caption{\label{fig_concept}\textbf{End-to-end inverse design of a 3D printed micro ion trap.} \textbf{a}, Conventional design~\cite{xu3DprintedMicroIon2025}, colored by electrical net. RF $\pm U$ carry RF signals at opposite polarities. RF, OUT, IN, and BASE each carry independent DC biases. The red dot marks the approximate ion crystal position. \textbf{b}, Scanning electron micrograph of the printed cryogenic design. \textbf{c}, The Ba--Yb--Yb--Ba crystal with gate mode displacement (top), and the wrapped MS sequence (bottom). \textbf{d}, Channel infidelities $r_c$ of the conventional design in the cryogenic (12~K) and room-temperature environments. \textbf{e}, One design iteration: design variables are fed into electrostatic simulators to compute the pseudopotential. The equilibrium position and motion of the ion crystal are computed, numeric and analytic models compute the noise spectrum seen by this crystal, and accumulated noise and heating are integrated over a simulated gate, yielding the final per-channel infidelity. The backward pass returns the gradient of $J=\ln r$ with respect to all design variables, and each update is projected onto the fabrication and operating constraints.}
\end{figure*}

Here we develop an end-to-end inverse-design framework that directly minimizes the predicted infidelity of an entangling gate by co-designing both 3D printed electrodes with arbitrary shapes and gate protocol parameters (Fig.~\ref{fig_concept}). We develop a ten-error-channel infidelity model combining electrostatics, ion-crystal dynamics and gate control in a differentiable calculation returning a single predicted total gate infidelity. We use automatic differentiation and adjoint simulation to extract gradients of infidelity with respect to over a thousand geometry and protocol variables, and machine learning optimizers to minimize the predicted error, with fabrication constraints incorporated into each update~\cite{baydinAutomaticDifferentiationMachine2018,schoenholzJAXMDFramework2021,xueJAXFEMDifferentiableGPUaccelerated2023,morrisonEfficiencyMachineLearning2025}. We apply the framework to design traps optimized for both cryogenic and room-temperature environments, and fabricate both designs. Relative to a state-of-the-art printed trap~\cite{xu3DprintedMicroIon2025} operated with a conventional protocol, the predicted infidelity decreases by factors of 8.2 and 5.1 at cryogenic and room temperature, respectively.

\section*{Results}
We first introduce the operating points we design for as well as the state-of-the-art conventional design which serves as both our starting point for inverse design and our point of comparison, followed by the ten-channel infidelity model and optimization procedure. We then present the inverse-designed traps and their fabricated tapeouts.

\subsection*{Gate parameters}
The conventional design is the printed vertical Paul trap from Xu et al.~\cite{xu3DprintedMicroIon2025} (Fig.~\ref{fig_concept}a). Four symmetric radio-frequency (RF) blade electrodes surround the vertical ion axis in the center of a 1 mm chip, above patterned DC electrodes. The DC electrodes are also printed, as in Xu et al.~\cite{xu3DprintedMicroIon2025}. We evaluate this geometry using the ion crystal, laser system and noise conditions of a quantum charge-coupled device (QCCD) processor~\cite{pinoDemonstrationTrappedionQuantum2021}, a leading architecture for large-scale quantum processors. The axial crystal comprises $^{138}$Ba$^{+}$--$^{171}$Yb$^{+}$--$^{171}$Yb$^{+}$--$^{138}$Ba$^{+}$, with the two Yb ions encoding the qubits and the outer Ba ions providing sympathetic cooling~\cite{homeMemoryCoherenceSympathetically2009,pinoDemonstrationTrappedionQuantum2021}. We consider cryogenic (12~K) and room-temperature environments that differ only in surface heating rate and radial mode occupation. At 12~K, the reference heating rate for a single $^{171}$Yb$^{+}$ ion at 0.97~MHz is $10^3$~quanta~s$^{-1}$ (similar to that reported in leading commercial labs~\cite{pinoDemonstrationTrappedionQuantum2021}), and the radial mode occupation is 0.3 phonons. At room temperature, the corresponding values are $10^5$~quanta~s$^{-1}$~\cite{labaziewiczSuppressionHeatingRates2008,sedlacekDistanceScalingElectricfield2018} and 3 phonons.

We model a wrapped M{\o}lmer--S{\o}rensen (MS) gate~\cite{sorensenQuantumComputationIons1999,sorensenEntanglementQuantumComputation2000,leePhaseControlTrapped2005,pinoDemonstrationTrappedionQuantum2021} with the highest-frequency axial mode serving as our gate bus mode (Fig.~\ref{fig_concept}c). A bichromatic Raman pulse of duration $T$, with $\sin^2$ ramps of duration $\tau_r$, applies a spin-dependent force. Two $\pi/2$ wrapper pulses, each of duration $t_w$ and separated from the MS pulse by a gap $t_g$, rotate the qubit axes onto the MS axis and back. The wrappers use the same beams, cancelling any optical phase offsets that remain constant throughout the sequence and thereby eliminating the additional infidelity these could otherwise cause. The Raman detuning is set by the available laser power.

\subsection*{Infidelity model}
We quantify performance by the average gate infidelity $r=1-F_{\mathrm{avg}}$, where $F_{\mathrm{avg}}$ averages fidelity to the ideal gate over pure input states~\cite{nielsenSimpleFormulaAverage2002}, and linearly approximate it as the sum of ten error channels,
\begin{equation}
r=\sum_{c}r_c,
\label{eq_r}
\end{equation}
where $r_c$ is the contribution of error source $c$ to the driven gate (Methods). The channels comprise ion-position phase noise, laser phase noise, photon scattering, mode-frequency noise, off-resonant spectator modes, Debye--Waller errors, motional heating, off-resonant carrier excitation, laser-intensity noise and wrapper-pulse motional leakage. Position noise arises when electrode-voltage or surface field fluctuations displace the qubits relative to the laser phase. Mode-frequency noise results from anharmonic cross-Kerr coupling to thermal phonons, predominantly in radial modes, whereas Debye--Waller errors describe thermal fluctuations in the coupling strength. The full formulas for each included error channel are provided in Supplementary Information, Note 1. We also evaluate other small, neglected error sources in the Supplementary Information, Note 2.

Each channel is evaluated using simulated electrostatic fields from the electrodes (Fig.~\ref{fig_concept}e). We use a differentiable, GPU-accelerated boundary-element simulation~\cite{hongGuidelinesDesigningSurface2016} to extract multipole expansions of the electric potential, as well as a tensor $Q$ describing the coupling of independent surface patch potentials to the ion to compute the surface field noise~\cite{lowFinitegeometryModelsElectric2011}. We then run a convex optimization to determine the optimal DC bias on each electrode for both trapping and for cancelling static stray electric fields. The RF drive, the power-limited Raman detuning, crystal modes and anharmonic couplings, and heating rates and occupations are then computed using the formulas in Supplementary Information, Note 1. The model uses thirteen assumed experimental and environmental inputs derived from literature (Supplementary Table~1).

\subsection*{Optimization procedure}
We parameterize both the geometry and gate variables (Fig.~\ref{fig_concept}e). Electrode geometry is parameterized by 780 RF-blade control-point coordinates and 264 normal displacements of the DC outlines (Methods). The operating point is specified by the ion height $z_0$ and axial curvature $a_2$, which determine the DC voltages and RF drive. The gate variables are $T$, $\tau_r$, $t_w$ and $t_g$ (Fig.~\ref{fig_concept}c). A forward calculation returns the predicted gate infidelity $r$, and a backward calculation evaluates the gradient of $J=\ln r$.

For the baseline comparison, we evaluate the conventional design and protocol drawn from the literature (Methods). Its predicted infidelity is $r=3.19\times10^{-4}$ at 12~K and $1.16\times10^{-3}$ at room temperature (Fig.~\ref{fig_concept}d). Ion-position phase noise is the largest contribution in both environments, followed by photon scattering at 12~K and motional heating at room temperature.

\begin{figure*}[!t]
\centering
\includegraphics[width=\textwidth]{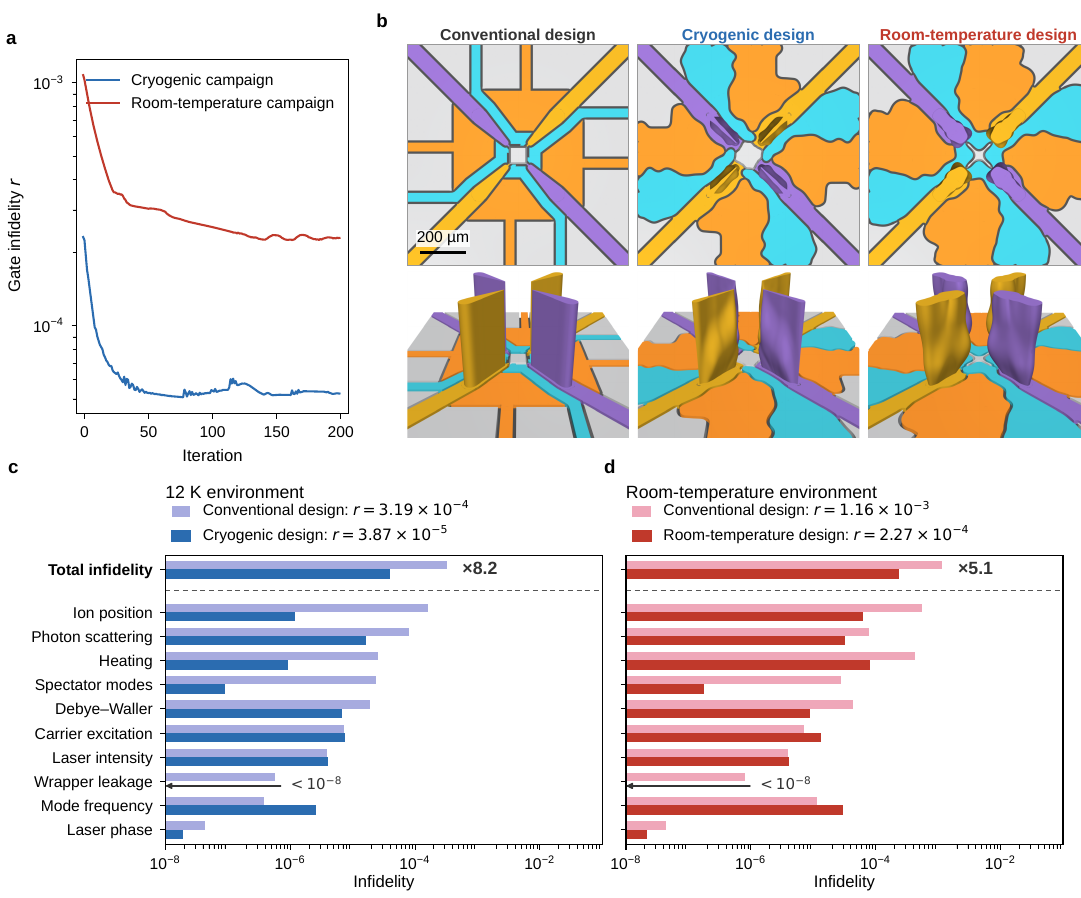}
\caption{\label{fig_results}\textbf{Co-design in the cryogenic and room-temperature environments.} \textbf{a}, Infidelity $r$ along both campaigns, each in its own environment. \textbf{b}, Electrode geometry of the conventional design and of the final cryogenic and room-temperature designs, colored by electrical net as in Fig.~\ref{fig_concept}a: the whole 1-mm cell seen from above (top) and the trap region (bottom). \textbf{c},\textbf{d}, Channel infidelities $r_c$ of the conventional design and protocol (light colors) and of the design for each environment at its final operating point: the cryogenic design at 12~K (\textbf{c}) and the room-temperature design at room temperature (\textbf{d}). Channels below $10^{-8}$ are marked. The top bars, above the dashed line, give the total infidelity and the infidelity reduction of each design relative to the conventional design.}
\end{figure*}

Automatic differentiation evaluates derivatives of the infidelity model with respect to the DC multipole matrix, RF multipoles and $Q$~\cite{baydinAutomaticDifferentiationMachine2018,paszkePyTorchImperativeStyle2019}, and one adjoint boundary-element solve propagates them to the shape variables~\cite{gilesIntroductionAdjointApproach2000}. The median iteration time is 1.4~min, and a full campaign requires approximately 6~h.

Fabrication and operating requirements constrain each update through projection and smooth penalties (Methods). The trench constraints maintain DC-electrode separations within the 5--15-$\mu$m process window. An exclusion constraint keeps electrodes outside a 75-$\mu$m sphere around the ion~\cite{xu3DprintedMicroIon2025}, and optical-access cones for laser beams and fluorescence collection are kept clear of material. Further constraints enforce minimum pad width, limits on RF and DC amplitude, linear-crystal stability against zigzag deformation and the minimum 600~V~m$^{-1}$ static stray electric field the DC pads must be able to cancel while maintaining the trap and without exceeding the maximum allowed DC bias.

We performed two campaigns of 200 Adam iterations~\cite{kingmaAdamMethodStochastic2015} from the same conventional design, one for each environment (Fig.~\ref{fig_results}a). Most of the reduction in predicted infidelity occurred within the first 40 iterations, alongside changes in DC-electrode shape and suppression of voltage-induced position noise.

\subsection*{Inverse-designed traps}
The final geometries are shown in Fig.~\ref{fig_results}b. The cryogenic design has a predicted infidelity of $r=3.87\times10^{-5}$ at 12~K, a factor of 8.2 below the baseline. The room-temperature design reaches $2.27\times10^{-4}$ at room temperature, a factor of 5.1 below the baseline (Fig.~\ref{fig_results}c,d and Table~\ref{tab_perf}). 

\begin{table}[!t]
\centering
\caption{\label{tab_perf}\textbf{Predicted performance.} Channel infidelities $r_c$ of the conventional design and protocol, and of each design in its own environment: the cryogenic design (cryo.) at 12~K and the room-temperature design (RT) at room temperature. The improvement is $r$ of the conventional design divided by $r$ of the design.}
\footnotesize
\setlength{\tabcolsep}{2.5pt}
\begin{tabular}{lcccc}
\toprule
 & \multicolumn{2}{c}{12 K} & \multicolumn{2}{c}{room temperature} \\
\cmidrule(lr){2-3}\cmidrule(lr){4-5}
channel infidelity & conventional & cryo. & conventional & RT \\
\midrule
ion position & $1.59\times10^{-4}$ & $1.16\times10^{-6}$ & $5.60\times10^{-4}$ & $6.09\times10^{-5}$ \\
photon scattering & $7.95\times10^{-5}$ & $1.60\times10^{-5}$ & $7.95\times10^{-5}$ & $3.13\times10^{-5}$ \\
heating & $2.55\times10^{-5}$ & $9.04\times10^{-7}$ & $4.28\times10^{-4}$ & $7.97\times10^{-5}$ \\
spectator modes & $2.41\times10^{-5}$ & $8.82\times10^{-8}$ & $2.81\times10^{-5}$ & $1.71\times10^{-7}$ \\
Debye--Waller & $1.88\times10^{-5}$ & $6.50\times10^{-6}$ & $4.29\times10^{-5}$ & $8.64\times10^{-6}$ \\
carrier excitation & $7.14\times10^{-6}$ & $7.50\times10^{-6}$ & $7.14\times10^{-6}$ & $1.29\times10^{-5}$ \\
laser intensity & $3.95\times10^{-6}$ & $3.95\times10^{-6}$ & $3.95\times10^{-6}$ & $3.95\times10^{-6}$ \\
wrapper leakage & $5.77\times10^{-7}$ & $2.37\times10^{-11}$ & $7.95\times10^{-7}$ & $2.16\times10^{-11}$ \\
mode frequency & $3.86\times10^{-7}$ & $2.52\times10^{-6}$ & $1.16\times10^{-5}$ & $2.96\times10^{-5}$ \\
laser phase & $4.29\times10^{-8}$ & $1.76\times10^{-8}$ & $4.29\times10^{-8}$ & $1.99\times10^{-8}$ \\
\midrule
total infidelity $r$ & $3.19\times10^{-4}$ & $3.87\times10^{-5}$ & $1.16\times10^{-3}$ & $2.27\times10^{-4}$ \\
improvement & -- & 8.2 & -- & 5.1 \\
\bottomrule
\end{tabular}
\end{table}

\begin{table}[!t]
\centering
\caption{\label{tab_op}\textbf{Operating points.} Operating points of the conventional design and protocol, and of the cryogenic (cryo.) and room-temperature (RT) designs, each in its own environment. The conventional design has the same operating point in both environments, $a_2^{\mathrm{ref}}$ is its axial curvature, and the wrapper gap $t_g$ is zero throughout. $H_x$ and $H_z$ are the compensation ranges along $x$ and $z$, and the zigzag margin measures the stability of the linear crystal.}
\footnotesize
\setlength{\tabcolsep}{4pt}
\begin{tabular}{lccc}
\toprule
 operating point & conventional & cryo. & RT \\
\midrule
ion height $z_0$ ($\mu$m) & 180 & 203 & 227 \\
axial curvature $a_2/a_2^{\mathrm{ref}}$ & 1.000 & 1.632 & 1.820 \\
MS pulse $T$ ($\mu$s) & 15.94 & 20.25 & 16.00 \\
ramp $\tau_r$ ($\mu$s) & 1.50 & 2.27 & 6.12 \\
wrapper $t_w$ ($\mu$s) & 2.0 & 5.9 & 6.0 \\
Raman wavelength $\lambda$ (nm) & 376.6 & 400.0 & 388.0 \\
gate mode $f_g$ (MHz) & 5.15 & 6.57 & 6.94 \\
RF drive $f_{\mathrm{RF}}$ (MHz) & 57.4 & 60.3 & 57.3 \\
compensation $H_x$ (V~m$^{-1}$) & 1012 & 875 & 640 \\
compensation $H_z$ (V~m$^{-1}$) & 1609 & 735 & 1276 \\
zigzag margin (MHz$^2$) & 17.3 & 12.4 & 6.7 \\
RF strength $C_{22}$ & 0.567 & 0.627 & 0.566 \\
\bottomrule
\end{tabular}
\end{table}

Geometry and control change together (Table~\ref{tab_op}; see Supplementary Fig.~4 for traces of control parameters during optimization). In both designs, the ion height increases, by 23~$\mu$m (cryogenic) and 47~$\mu$m (room temperature), and the wrapper duration approaches or reaches its upper bound, slightly reducing position-noise sensitivity. The Raman wavelength increases, limited by the power required at the selected gate duration, thereby reducing scattering. The room-temperature design has longer ramps and stronger axial confinement than the cryogenic design.

The error budgets identify suppression of voltage-induced axial fields as the main geometric mechanism (Fig.~\ref{fig_results}c,d). In the conventional design, DC voltage fluctuations, particularly on the RF-blade bias, displace the qubits relative to the optical phase. Reshaping the electrodes reduces the summed squared axial field per volt, $\sum_eC_{1e}^2$ in equation~(\ref{eq_pos}), by factors of 423 and 24 for the cryogenic and room-temperature designs, respectively, while retaining axial confinement and compensation capability. The corresponding position-error contribution decreases from $1.5\times10^{-4}$ to $1.1\times10^{-7}$ and $1.6\times10^{-6}$. The room-temperature design also reduces the surface-noise contribution to the axial field. In the residual budgets, photon scattering, carrier excitation from beat-note phase noise, Debye--Waller errors and intensity noise dominate at 12~K; the gate mode heats slowly because it couples only to field gradients~\cite{kingCoolingCollectiveMotion1998,jamesTheoryHeatingQuantum1998}. Heating and surface-field-induced position noise dominate at room temperature. 

\subsection*{Fabrication}
\begin{figure*}[!t]
\centering
\includegraphics[width=\textwidth]{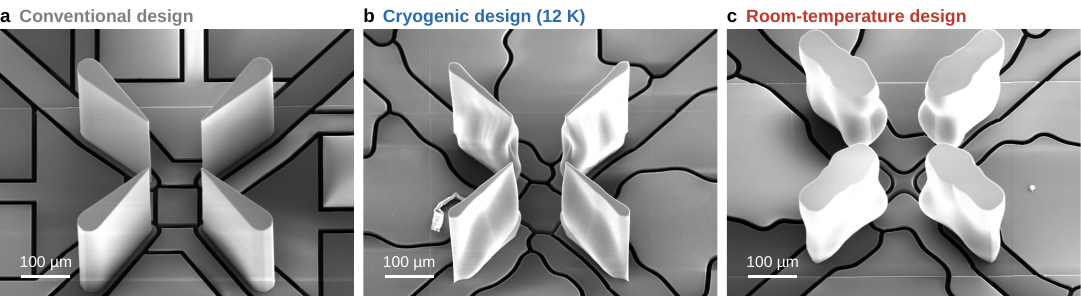}
\caption{\label{fig_devices}\textbf{Printed traps.} Scanning electron micrographs of the four RF blades of the conventional design (\textbf{a}), the cryogenic design (\textbf{b}) and the room-temperature design (\textbf{c}).}
\end{figure*}
After optimization, electrode gaps are adjusted to the printed trench width and a minor repair step with minimal performance impact ensures full fabricability, followed by tapeout. The fabricated devices are shown in Fig.~\ref{fig_devices} and Fig.~\ref{fig_concept}b. The optimized RF blades have height-dependent cross-sections. In the cryogenic design, they widen below the ion and narrow above its height; in the room-temperature design, they are wider (Fig.~\ref{fig_devices}b,c). The devices were fabricated with two-photon polymerization using Nanoscribe QX. Fabricated devices imaged with SEM show excellent fidelity to the CAD, demonstrating the effectiveness of the in-loop fabrication constraints.

\section*{Discussion}
We create a computational framework for co-design of ion-trap electrodes and gate parameters against a differentiable model of total gate infidelity, and demonstrate it by designing and fabricating two 3D printed micro ion traps. The final designs found the optimal trade-offs needed to lower total infidelity subject to performance and fabrication constraints. The algorithm makes full use of the rich design freedom offered by freeform 3D inverse design, exploring a far larger design space than would be possible with 2D surface traps, or with simple parameter sweeps of a handful of geometric variables.

The predicted improvements from our specific designs remain conditional on the model assumptions. Noise and cooling parameters are taken from the literature rather than measured on the fabricated traps; the spectra are white, $1/f$ or quasi-static, and surface noise is assumed to be uncorrelated (see Supplementary Note~3 for a discussion of how noise correlation might change the infidelity budget). The calculation describes one gate on a four-ion crystal at a single site and omits a number of infidelity channels which are small at the stated operating points (Supplementary Note~2). Summing channel contributions assumes small, independent errors. 

Our gate infidelity model, as well as our parameterization and optimization scheme, has potential utility beyond the example operating points we explore, and even for architectures besides 3D printed traps. The infidelity model may be applied to a wide array of trapped ion systems intended for gate operations by simply changing the assumed parameters in Supplementary Table 1 or gate model to match the temperature, noise, power limits, and pulse sequence a given use case demands. The relative contributions of the error channels follow from the physical model, eliminating the need for ad hoc weights on competing objective function terms. The resolved error budgets also identify priorities for further improvement. In our designs, for example, laser-system errors are prominent at 12~K, whereas surface electric-field noise limits room-temperature performance. Changing the starting geometry and location of the spline-defined mutable elements within the trap would allow optimization of surface traps or potentially even benchtop-scale devices as well.

Fabrication of both designs provides a basis for experimental tests of the predicted gate errors. Metalens-array-based 3D nanolithography, which produces 100-nm-scale features in parallel over inch-scale fields~\cite{gu3DNanolithographyMetalens2025}, may also support arrays of freeform traps tailored to local operating conditions~\cite{taniguchiFeasibilityStudy3DPrinted2025}, though this will require co-design of junctions and ion transport as well. End-to-end inverse design, connecting highly mutable freeform geometry and protocols directly to high-level performance metrics such as gate infidelity via a differentiable physics model, is therefore well positioned to become a powerful tool in designing future trapped ion hardware.

\section*{Methods}
\subsection*{Model and operating point}
We simulate one quarter of the central $1\times1$~mm$^2$ cell, with printed DC electrodes 30~$\mu$m high and RF blades extending from 30 to 300~$\mu$m above the floor. We compute potentials with constant-charge triangular boundary elements~\cite{wiltonPotentialIntegralsUniform1984,gragliaNumericalIntegrationLinear1993}, treating the chip as electrically floating with no additional conductors. An order-eight solid-harmonic expansion gives the DC multipole coefficient matrix $C$, RF multipoles and local three-dimensional potential. The common-electrode coefficients follow from the uniform potential produced by equal biases on all electrodes. We report RF strength as the normalized quadrupole coefficient $C_{22}$. The response $\lambda_{lj}$ of axial coefficient $a_l$ to unit potential on panel $j$ gives the surface-noise tensor $Q_{ll'}=\sum_j\lambda_{lj}\lambda_{l'j}/A_j$, where $A_j$ is panel area~\cite{lowFinitegeometryModelsElectric2011}.

For each geometry, we select DC biases by convex optimization to minimize the axial-field response to noise proportional to each bias, subject to zero axial field, the requested curvature $a_2$, a bound on the cubic coefficient $a_3$ and the voltage limit. We differentiate the solution through its optimality conditions. The RF drive uses the largest allowed radial confinement, at Ba$^{+}$ Mathieu parameter $q=0.4$ and $V_{\mathrm{RF}}=150$~V, with $\Omega_{\mathrm{RF}}=(2\sqrt3\,e\,c_{22}V_{\mathrm{RF}}/qm_{\mathrm{Ba}})^{1/2}$, where $e$ is the elementary charge and $m_{\mathrm{Ba}}$ the Ba$^{+}$ mass.

We use environmental and laser parameters achievable by a university laboratory system with a similar design to the one used by Xu et al.~\cite{xu3DprintedMicroIon2025}. The Raman beams provide 0.67~W total power~\cite{mooreLaserinducedErrorsTrapped2023} at a 10-$\mu$m waist. We choose the largest detuning that supplies the required gate drive, up to a wavelength of 400~nm, within the range of commercial watt-class lasers~\cite{novaceneSolstisDoublet}. Supplementary Note~1 gives the detuning-dependent coupling and power margin. Supplementary Table~1 lists the operating bounds and all assumed inputs.

We compute the axial equilibrium from the DC potential $\sum_ka_kz^k$ and Coulomb interaction, then diagonalize the mass-weighted Hessian to obtain mode frequencies and zero-point amplitudes $\zeta_{im}$. The axial Raman wave-vector difference $\Delta k=2.36\times10^7$~m$^{-1}$ sets the Lamb--Dicke factors. The full three-dimensional DC potential, RF pseudopotential and Coulomb interaction give all twelve ion crystal modes along all axes, as well as their cubic and quartic couplings. We calculate thermal cross-Kerr shifts of the gate mode by second-order perturbation theory~\cite{roosNonlinearCouplingContinuous2008,nieCoherenceLimitTrappedIon2009}.

\subsection*{Noise, heating and cooling}
We model surface field noise with $S_E\propto f^{-\alpha}$ and $\alpha=1$~\cite{labaziewiczSuppressionHeatingRates2008,sedlacekDistanceScalingElectricfield2018}. Its amplitude $A_H$ reproduces the assumed single-ion heating rate at 0.97~MHz in the conventional design and is held fixed as geometry changes; each design's $Q$ sets its spatial noise coupling. DC electrodes carry independent white voltage noise of $S_V^{0\,1/2}=200$~nV~Hz$^{-1/2}$~\cite{sinaraZotino5432Datasheet}, filtered at first order with $f_{\mathrm{LP}}=100$~kHz to retain transport bandwidth~\cite{kaushalShuttlingbasedTrappedionQuantum2020}. With $S_V(f)=S_V^0/[1+(f/f_{\mathrm{LP}})^2]$, the axial-mode heating rate is
\begin{equation}
\begin{split}
\Gamma_m={}&\frac{e^2}{2\hbar^2}\Big[A_H\Big(\frac{f_m}{f_0}\Big)^{-\alpha}\sum_{l,l'}v_{ml}Q_{ll'}v_{ml'}\\
&+S_V(f_m)\sum_e\Big(\sum_lv_{ml}C_{le}\Big)^2\Big],
\end{split}
\label{eq_heat}
\end{equation}
where $f_m$ is the mode frequency, $v_{ml}=l\sum_i\zeta_{im}\bar z_i^{\,l-1}$, $\bar z_i$ is the equilibrium ion position, $C_{le}$ is axial coefficient $a_l$ per volt on electrode $e$, $f_0=1$~MHz and $\hbar$ is the reduced Planck constant. Axial occupations combine a cooling floor with heating balanced by sympathetic cooling proportional to Ba participation. Radial occupations are fixed at 0.3 for 12~K~\cite{burtonTransportMultispeciesIon2023} and 3 for room temperature. We assume white Raman beat-note phase noise and fractional intensity fluctuations between calibrations~\cite{gaeblerHighFidelityUniversalGate2016}, with values and sources in Supplementary Table~1. Supplementary Note~3 tests alternative surface-noise correlations.

\subsection*{Gate model and error channels}
We propagate the axial-mode phase-space trajectories in each spin sector, choosing the beat note to close the gate-mode loop and the drive amplitude to produce the required phase with all modes included. Each error channel measures the added infidelity from one source. Phase noise with spectral density $S(f)$ contributes $\frac45\int S(f)W(f)df$, where $W$ is computed by exact simulation of two qubits and the gate mode and tabulated in $T$, $t_w$ and $t_g$ (Supplementary Note~1). For axial-field-induced displacements $z_j(f)$ of the qubit ions, define the optical-phase response per unit field as $g(f)=\frac{\Delta k}{2}\sum_jz_j(f)/E$ and $g_0=g(0)$. The position error is
\begin{equation}
\begin{split}
r_{\mathrm{pos}}={}&\frac45\,g_0^2\Big[S_V^0\sum_eC_{1e}^2\int\frac{W(f)\mathcal{M}(f)[g(f)/g_0]^2}{1+(f/f_{\mathrm{LP}})^2}df\\
&+A_HQ_{11}\int W(f)\mathcal{M}(f)\Big[\frac{g(f)}{g_0}\Big]^2\Big(\frac{f}{f_0}\Big)^{-\alpha}df\Big],
\end{split}
\label{eq_pos}
\end{equation}
where $\mathcal{M}(f)$ is 1 below half the lowest mode frequency and 0 above it, separating position noise from resonant heating. Photon scattering contributes $\frac34$ of the scattering probability~\cite{haljanEntanglementTrappedionClock2005}, with detuning-dependent rates from ref.~\cite{mooreLaserinducedErrorsTrapped2023}. Supplementary Note~1 gives all ten channel expressions, including thermal averaging, spectator-mode effects and wrapper errors. It also states the small-independent-error approximation, fixed Raman wave vector and fixed-ramp filter-function approximation. We minimize $J=\ln r$ and evaluate omitted mechanisms separately in Supplementary Note~2.

\subsection*{Parameterization and constraints}
We represent RF blades by ruled lofts through 30 planar control points on a half cross-section at 13 heights, mirrored about the blade diagonal, giving 780 shape variables. DC outlines use 264 normal displacements at B-spline knots spaced approximately 10~$\mu$m apart; pedestals follow the blade feet. Electrode topology is fixed. An active-set constraint enforces the 75-$\mu$m ion exclusion sphere. Optical-access cones and blade smoothness enter through smooth hinge terms; other constraints are hard. We project updates onto linearized constraints for RF strength, reachable curvature, compensation range, zigzag stability, minimum pad width of 40~$\mu$m and trench geometry, using gradients from the same backward calculation. Supplementary Table~1 gives the bounds, including the 600~V~m$^{-1}$ compensation margin above the 500~V~m$^{-1}$ operating requirement.

\subsection*{Optimization}
We update shapes and operating parameters jointly with Adam~\cite{kingmaAdamMethodStochastic2015} and project DC steps using OSQP~\cite{stellatoOSQPOperatorSplitting2020}. Both campaigns run for 200 iterations on meshes of approximately 20,000--23,000 panels per sector, rebuilt at each step. Gradients differentiate the current discretized model but exclude blade-cap derivatives; the caps are re-meshed from the top cross-section at each iteration.

\subsection*{Final evaluation}
We adjust the final trenches to the printed width, recompute electrostatics and re-optimize $a_2$ and $T$ under the same constraints. The conventional design and protocol are evaluated with the same electrostatic procedure, using ion height 180~$\mu$m~\cite{xu3DprintedMicroIon2025}, Raman wavelength 376.6~nm~\cite{mooreLaserinducedErrorsTrapped2023}, $T=15.9$~$\mu$s, $\tau_r=1.5$~$\mu$s~\cite{pinoDemonstrationTrappedionQuantum2021} and $t_w=2$~$\mu$s. The reported gains therefore include geometry and protocol changes.

\subsection*{Fabrication}
We extend the final geometries to the 1.35-mm chip and add electrode undercuts to shadow trench walls during metallization. Both traps were fabricated by microscale 3D printing, using Nanoscribe QX printer. The designs were processed using DescribeX software and printed on a 525- or 2000-$\mu$m-thick silicon wafer. The slicing spacing was set to 0.3 $\mu$m and the hatching spacing was set to 0.3 $\mu$m. The printed parts were developed in propylene glycol monomethyl ether acetate (PGMEA) solvent and isopropyl alcohol for approximately 30 min. Then the parts were coated using a benchtop sputter coater with 50-100 nm of Au and imaged using FEI Apreo scanning electron microscope (SEM).

\subsection*{Implementation}
We implement the model in Python using PyTorch~\cite{paszkePyTorchImperativeStyle2019}, NumPy~\cite{harrisArrayProgrammingNumPy2020} and SciPy~\cite{virtanenSciPyFundamentalAlgorithms2020}, with Shapely for geometry and gmsh~\cite{geuzaineGmsh3DFinite2009}/Open CASCADE for fabrication models. Boundary-element calculations run on Nvidia A100 and B200 GPUs and the infidelity model on a CPU.

\section*{Data availability}
The data and code is available on GitHub at \url{https://github.com/Ma-Lab-Cal/vertical-paul-trap-inverse-design}~\cite{morrisonPaulTrapInverseDesign2026}.

\subsection*{Use of large language models}
Claude by Anthropic and Codex by OpenAI were used to help write simulation, optimization, analysis and plotting scripts and to draft and edit the text; the authors checked all code and results, edited the text and take full responsibility for them.

\section*{Acknowledgements}
K.T. thanks Ke.Sun and Bingran.You for helpful discussions. This material is based upon work supported by the U.S. Department of Energy, Office of Science, Office of Basic Energy Sciences, as part of the Genesis Mission National Science and Technology Challenges under Award Number DE-SC0026605. Part of this work was performed under the auspices of the U.S. Department of Energy by Lawrence Livermore National Laboratory under contract DE-AC52-07NA27344 and LLNL review and release number LLNL-JRNL-2027098. 

\section*{Author contributions}
N.M. developed the differentiable boundary-element engine, the infidelity model and the optimization framework, performed the study and wrote the manuscript. X.H. helped with code development. K.T., N.B. and H.H. helped develop the gate model. A.P. and X.X. fabricated the devices. E.Y.M. conceived and supervised the project. All authors discussed the results and edited the manuscript.

\section*{Competing interests}
The authors declare no competing interests.

\bibliography{references}

\end{document}